\documentclass[preprint,a4paper]{aastex631}

\usepackage[utf8]{inputenc}
\usepackage{textgreek}
\usepackage{amsmath,amssymb,bm}
\usepackage{booktabs}
\usepackage{natbib}
\usepackage{graphicx}
\usepackage{upgreek}
\usepackage{placeins}

\shorttitle{Data Processing for AIMS Imaging FTIR}
\shortauthors{Wang et al.}

\begin{document}

\title{A Data Processing Method for AIMS Imaging FTIR}

\correspondingauthor{Shou-Lin Wei and Xian-Yong Bai}
\email{weishoulin@kust.edu.cn, xybai@bao.ac.cn}

\author[0009-0002-1546-8442]{Jin-Liang Wang}
\affiliation{School of Computational Science and Electronics, Hunan Institute of Engineering, Xiangtan 411104, China}
\affiliation{State Key Laboratory of Solar Activity and Space Weather, National Astronomical Observatories, Chinese Academy of Sciences, Beijing 100101, People's Republic of China}

\author[0009-0008-7783-945X]{Shou-Lin Wei}
\affiliation{Faculty of Information Engineering and Automation, Kunming University of Science and Technology, Kunming 650500, China}

\author[0000-0003-2686-9153]{Xian-Yong Bai}
\affiliation{State Key Laboratory of Solar Activity and Space Weather, National Astronomical Observatories, Chinese Academy of Sciences, Beijing 100101, People's Republic of China}
\affiliation{School of Astronomy and Space Science, University of Chinese Academy of Sciences, Beijing 100049, China}
\affiliation{Institute for Frontiers in Astronomy and Astrophysics, Beijing Normal University, Beijing 102206, China}

\author{Jia-Wei He}
\affiliation{Xi'an Institute of Optics and Precision Mechanics, Chinese Academy of Sciences, Xi'an 710119, China}

\author{Zi-Yao Hu}
\affiliation{State Key Laboratory of Solar Activity and Space Weather, National Astronomical Observatories, Chinese Academy of Sciences, Beijing 100101, People's Republic of China}
\affiliation{School of Astronomy and Space Science, University of Chinese Academy of Sciences, Beijing 100049, China}

\author[0000-0003-1675-1995]{Xiao Yang}
\affiliation{State Key Laboratory of Solar Activity and Space Weather, National Astronomical Observatories, Chinese Academy of Sciences, Beijing 100101, People's Republic of China}

\author[0009-0008-8637-4498]{Yu-Yang Ye}
\affiliation{State Key Laboratory of Solar Activity and Space Weather, National Astronomical Observatories, Chinese Academy of Sciences, Beijing 100101, People's Republic of China}
\affiliation{School of Astronomy and Space Science, University of Chinese Academy of Sciences, Beijing 100049, China}

\author{Zhe-Han Zheng}
\affiliation{State Key Laboratory of Solar Activity and Space Weather, National Astronomical Observatories, Chinese Academy of Sciences, Beijing 100101, People's Republic of China}
\affiliation{School of Astronomy and Space Science, University of Chinese Academy of Sciences, Beijing 100049, China}

\author[0000-0003-1988-4574]{Yuan-Yong Deng}
\affiliation{State Key Laboratory of Solar Activity and Space Weather, National Astronomical Observatories, Chinese Academy of Sciences, Beijing 100101, People's Republic of China}
\affiliation{School of Astronomy and Space Science, University of Chinese Academy of Sciences, Beijing 100049, China}
\affiliation{Xinjiang Astronomical Observatory, Chinese Academy of Sciences, Urumqi 830011, People's Republic of China}

\author[0000-0001-8950-3875]{Kai-Fan Ji}
\affiliation{Yunnan Observatories, Chinese Academy of Sciences, Kunming 650216, People's Republic of China}
\affiliation{School of Astronomy and Space Science, University of Chinese Academy of Sciences, Beijing 100049, China}

\author{Lian-Wei Zhao}
\affiliation{Shanghai Institute of Technical Physics, Chinese Academy of Sciences, Shanghai 200080, China}

\begin{abstract}
The Mg I 12.32 $\mu$m line is a powerful diagnostic for solar magnetic fields owing to its strong Zeeman sensitivity and well-resolved triplet structure. The Accurate Infrared Magnetic field Measurements of the Sun (AIMS) facility observes this line with an imaging Fourier transform infrared spectrometer (FTIR), which records interferograms simultaneously from 128 detector elements and enables spatially resolved solar spectral reconstruction. This spatially resolved observing capability provides spectral information at different detector positions, but also introduces detector-element-dependent and spectral-dependent non-uniformities that can affect spectral consistency. We present a dedicated data-processing method for AIMS imaging FTIR observations. The method includes interferogram apodization, Fourier transformation, spectral extraction around the Mg I 12.32 $\mu$m line, flat-field-based correction of detector-element-dependent and spectral-dependent non-uniformities, spectral curvature correction, and optional suppression of residual structured patterns. GPU acceleration is applied to the Fourier transformation step, which is the main computational bottleneck for large interferogram datasets. Application of the proposed method to AIMS observations shows that the reconstructed spectra preserve the characteristic Zeeman triplet structure and remain consistent across detector elements. The method is applicable to both sit-and-stare and raster scan observations obtained by AIMS. For raster scan observations, it enables coherent reconstruction of spectral--spatial data cubes in which sunspot umbrae and penumbrae are clearly resolved. These results provide a reliable basis for subsequent quantitative magnetic-field diagnostics.
\end{abstract}


\section{Introduction}         
\label{sect:intro}

Magnetic fields play a fundamental role in solar activity and eruptive phenomena, and their accurate measurement is essential for understanding the underlying physical processes \citep{2022ARA&A..60..415T,LiTian2022,2025Univ...11..107Z}.

The Mg I 12.32 $\mu$m line is a particularly useful magnetic diagnostic because it has the highest Zeeman sensitivity among the solar spectral lines identified to date, and its triplet structure can be resolved for magnetic fields as weak as about 300~G \citep{1983ApJ...269L..61B, 1988ApJ...333..978D}. To obtain high-resolution mid-infrared spectra, Fourier transform infrared spectrometers (FTIRs) have commonly been employed because they provide accurate spectral sampling and precise spectral reconstruction \citep{1972ailt.conf..367B}. Previous FTIR observations have demonstrated the feasibility of using the Mg I 12.32 $\mu$m line for direct solar magnetic-field measurements \citep{1993ApJS...86..313H, 2000ApJ...533.1035M, 2002ApJ...568.1043J, 2007SoPh..241..213M}. However, the FTIR instruments used in these observations were point-source systems, for which scanning a solar active region required a relatively long time and consequently limited the temporal resolution. These studies provide the scientific motivation for the Accurate Infrared Magnetic field Measurements of the Sun (AIMS) facility, whose goal is to measure solar magnetic fields using the Mg I 12.32 $\mu$m line. To improve the scanning efficiency, AIMS employs an imaging FTIR system \citep{2025RAA....25g5020D}.

Unlike conventional point-source FTIR observations, an imaging FTIR records interferograms simultaneously from multiple detector elements. After Fourier transformation, spectra can be reconstructed separately for individual detector elements and further combined to form spectral-spatial data. This observing mode is well suited to AIMS, which uses a 128-element ($64 \times 2$) HgCdTe detector array to obtain mid-infrared interferograms from all detector elements \citep{2025RAA....25g5020D}. However, imaging FTIR observations also introduce data-processing difficulties that are less prominent in point-source measurements. The reconstructed spectral distributions may be affected by detector-element-dependent response variations, spectral-dependent instrumental modulation, residual background, spectral curvature across the detector array, and residual structured non-uniformities along both the spectral and detector-element axes. These effects may be weak in individual spectra, but they can introduce systematic inconsistencies among spectra reconstructed from different detector elements. They therefore need to be corrected before the data can be used for quantitative magnetic-field diagnostics.

Dedicated data-processing pipelines have been developed for a range of solar imaging spectroscopic instruments using gratings or Fabry--P\'erot interferometers. In solar observations, the CRISPRED pipeline for the CRISP imaging spectropolarimeter and the SSTRED framework for CRISP and CHROMIS observations demonstrate the importance of detector calibration, image restoration, metadata handling, and consistent processing of large imaging-spectroscopic datasets \citep{2015A&A...573A..40D, Lofdahl2021}. Other solar spectroscopic pipelines, including the SP\_PREP package for the Hinode Spectro-Polarimeter, the calibration procedures for CHASE/HIS, and the reduction method for NVST spectra, further show that flat-field correction, spectral alignment, geometric-distortion correction, and detector-dependent calibration are essential for producing reliable science-ready data \citep{2013SoPh..283..601L, Qiu2022, Cai2017}. Flat-field measurements for solar spectroscopic instruments also indicate that detector-response non-uniformity can be a major source of systematic error if not properly corrected \citep{Bai2019}. Regarding imaging spectroscopic instruments using FTIR in nighttime astronomy, the Herschel/SPIRE imaging Fourier transform spectrometer provides a directly relevant example. Its pipeline combines interferogram preprocessing, apodization, Fourier transformation, detector correction, phase correction, and spectral calibration to produce calibrated spectra from detector-based interferogram measurements \citep{Fulton2008, 2016MNRAS.458.1977F}. These previous studies show that imaging spectroscopic data reduction is not only a problem of interferogram-to-spectrum reconstruction, but also a detector-dependent calibration problem.

For AIMS observations, interferogram-to-spectrum reconstruction has previously been based on spectral inversion methods developed for mid-infrared FTIR measurements \citep{2021RAA....21..267B, 2023RAA....23l5010B}. These methods provide an important foundation for recovering spectra from interferograms. However, they were mainly developed for point-source measurements and background calibration, and they do not explicitly address the full detector-element characteristics of AIMS imaging FTIR data. AIMS observations include both sit-and-stare and raster scan modes. In the sit-and-stare mode, the instrument repeatedly records interferograms at a fixed solar position, which is useful for evaluating temporal behavior in various solar features. In the raster scan mode, interferogram sequences are acquired at different pointing positions to build spectral-spatial maps. Both observing modes generate large volumes of interferogram data and require repeated Fourier transformation, spectral extraction, detector-element correction, and spectral alignment. Efficient computation is therefore important for practical AIMS data reduction. In this work, GPU-based parallel computation is adopted for the Fourier transformation step, which must be repeatedly applied to large numbers of interferograms and represents the main computational bottleneck.

In this work, we present a dedicated data-processing method for AIMS imaging FTIR observations. This method is designed to provide calibrated spectra from raw interferometric measurements and to support subsequent magnetic-field diagnostics. The remainder of this paper is organized as follows. Section~\ref{sect:Obs} describes the AIMS instrumentation and observations. Section~\ref{sect:methods} presents the data-processing method in detail. Section~\ref{sect:result and discussion} presents the results and discusses the performance of the method. Finally, Section~\ref{sect:conclusion} summarizes the main conclusions.

\section{Instruments and Observations}
\label{sect:Obs}

AIMS is a ground-based solar facility designed for mid-infrared observations, with the primary goal of enabling direct measurements of magnetic fields through the Zeeman splitting of the Mg I 12.32 $\mu$m line. The system employs a 1 m off-axis Gregorian telescope coupled with an imaging FTIR, achieving a high spectral resolution better than $0.004\ \mathrm{cm^{-1}}$. The imaging FTIR is equipped with a 128-element HgCdTe detector arranged in a $64 \times 2$ configuration, enabling simultaneous acquisition of interferograms with a field of view of $96'' \times 3''$, with a pixel scale of $1.5''$ \citep{2025RAA....25g5020D}.

\begin{figure*}[!htbp]
        \centering
        \includegraphics[scale=0.75]{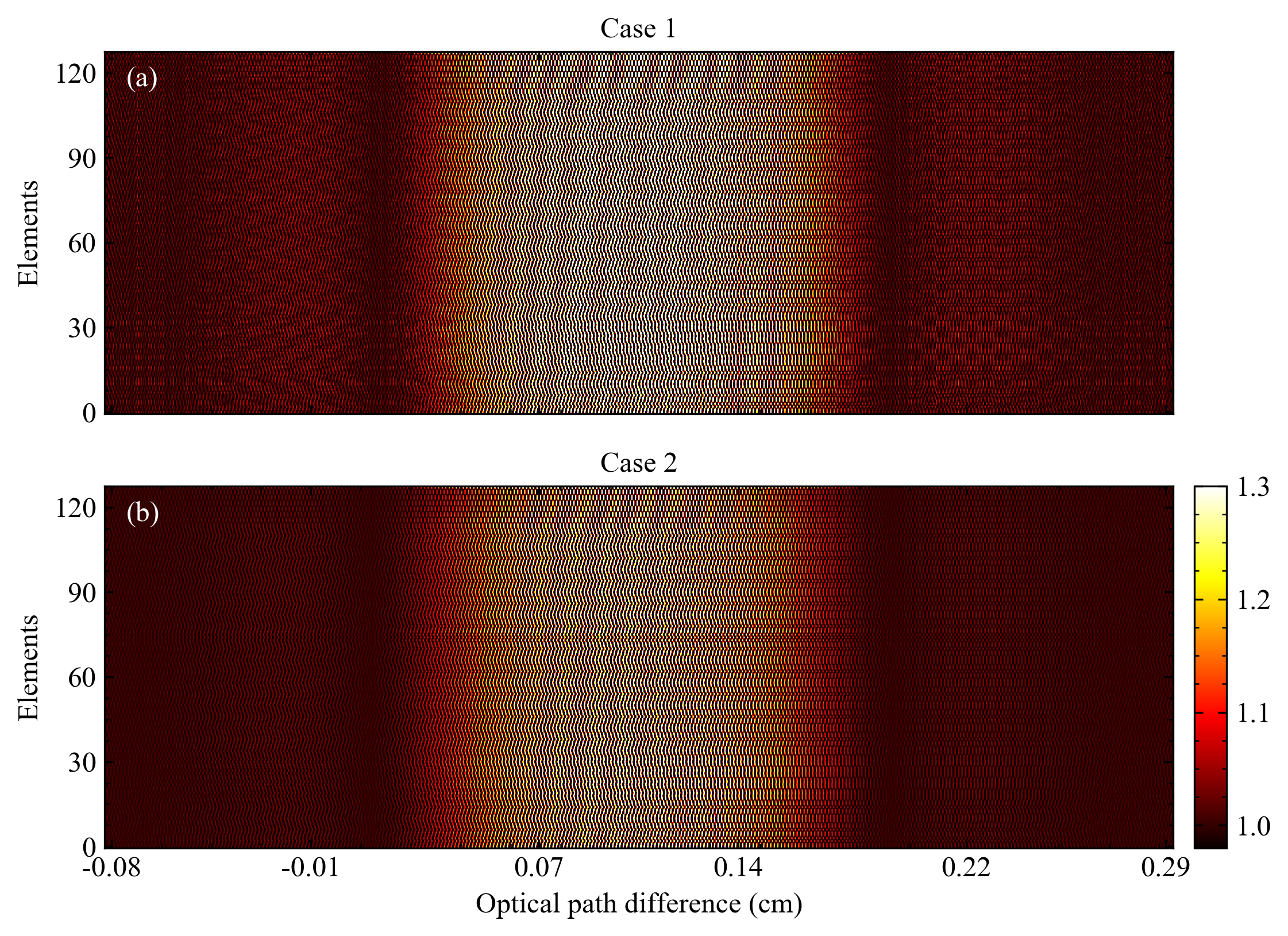}
    \caption{Interferograms near the zero path difference (ZPD) for two representative cases. Panels (a) and (b) correspond to Case 1 (NOAA AR13842, 2024 October 6, 03:43:36 UT) and Case 2 (NOAA AR14294, 2025 December 4, 06:32:14 UT), respectively. Only the region around the ZPD is shown for clarity, while the full optical path difference range extends to $\pm 132~\mathrm{cm}$. The horizontal axis represents optical path difference (cm), the vertical axis indicates the detector element index, and the color scale represents normalized interferogram intensity. The distribution of signals across detector elements reflects the simultaneous acquisition of interferograms by the imaging FTIR.}
    \label{fig: fig1}
\end{figure*}

\begin{figure*}[!htbp]
        \centering
        \includegraphics[scale=0.6]{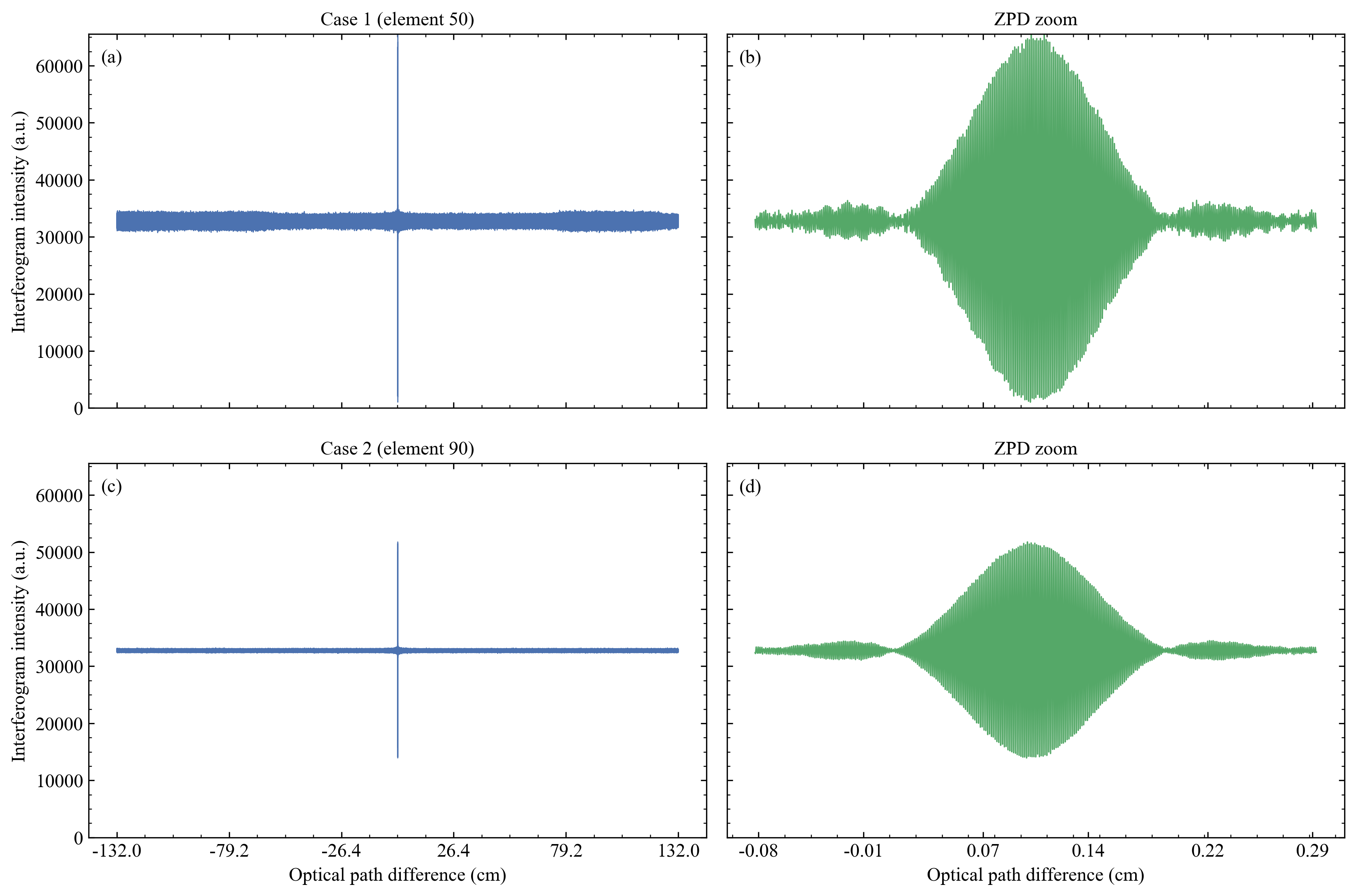}
    \caption{Complete interferograms for selected detector elements and enlarged views around the ZPD region. Panels (a) and (c) show the full interferograms for detector elements 50 (Case 1) and 90 (Case 2), respectively. Panels (b) and (d) present zoomed views around the ZPD. The horizontal axis indicates optical path difference (cm), and the vertical axis corresponds to interferogram intensity (arbitrary units). These profiles illustrate the modulation of the interferogram and the spectral resolving capability of the instrument.}
    \label{fig: fig2}
\end{figure*}

Interferograms are modulated by optical path differences and subsequently converted into spectra through Fourier transform \citep{bracewell1986fourier, colthup2012introduction}. Multiple observing modes centered around 12.32 $\mu$m allow the flexible selection of spectral bandwidth depending on the scientific objective. The imaging FTIR observations have a typical temporal resolution of approximately 30 s. Continuous observations generate large volumes of raw interferogram data, with an average daily data volume of about 600 GB. Since trial observations began in 2023, the AIMS imaging FTIR has accumulated extensive datasets covering all 128 detector elements. Figure~\ref{fig: fig1} shows representative raw interferograms near the zero path difference (ZPD), where the displayed optical path difference range is limited to $-0.08$ to 0.29 cm for clarity. The simultaneous acquisition across all detector elements enables direct comparison of interferogram signals among different channels and illustrates the detector-resolved structure of the dataset near the ZPD region. Figure~\ref{fig: fig2} presents one-dimensional interferograms for selected detector elements. The left panels show the full optical path difference range of $-132$ to 132 cm, whereas the right panels provide enlarged views of the ZPD region over $-0.08$ to 0.29 cm.

\section{Methods}
\label{sect:methods}

The data-processing method is designed to convert raw AIMS imaging FTIR interferograms into calibrated spectra suitable for quantitative analysis of the Mg I 12.32 $\mu$m line. The workflow consists of three main stages: interferogram-to-spectrum transformation, flat-field and spectral-curvature calibration, and optional suppression of residual structured patterns. We first describe the interferogram-to-spectrum transformation, which reconstructs the spectral distributions for all detector elements and provides the basis for the subsequent calibration steps.

\subsection{Interferogram-to-spectrum Transformation}
\label{sect:transformation}

The conversion from interferograms to spectra is a fundamental step in FTIR data reduction. Since the interferograms are sampled over a finite optical path difference, discontinuities arise at the boundaries, which lead to spectral leakage if the Fourier transform is applied directly. This effect distorts the reconstructed line profiles and must be mitigated prior to further calibration.

To reduce spectral leakage, an apodization function is applied to the interferograms before Fourier transformation. Different apodization functions modify the effective instrumental line shape, resulting in changes in both peak width and side-lobe structure. In this work, three commonly used apodization functions \citep{Harris1978}---rectangular, Hamming, and triangular apodizations---are evaluated using representative detector elements.

\begin{figure*}[!htbp]
        \centering
        \includegraphics[scale=0.6]{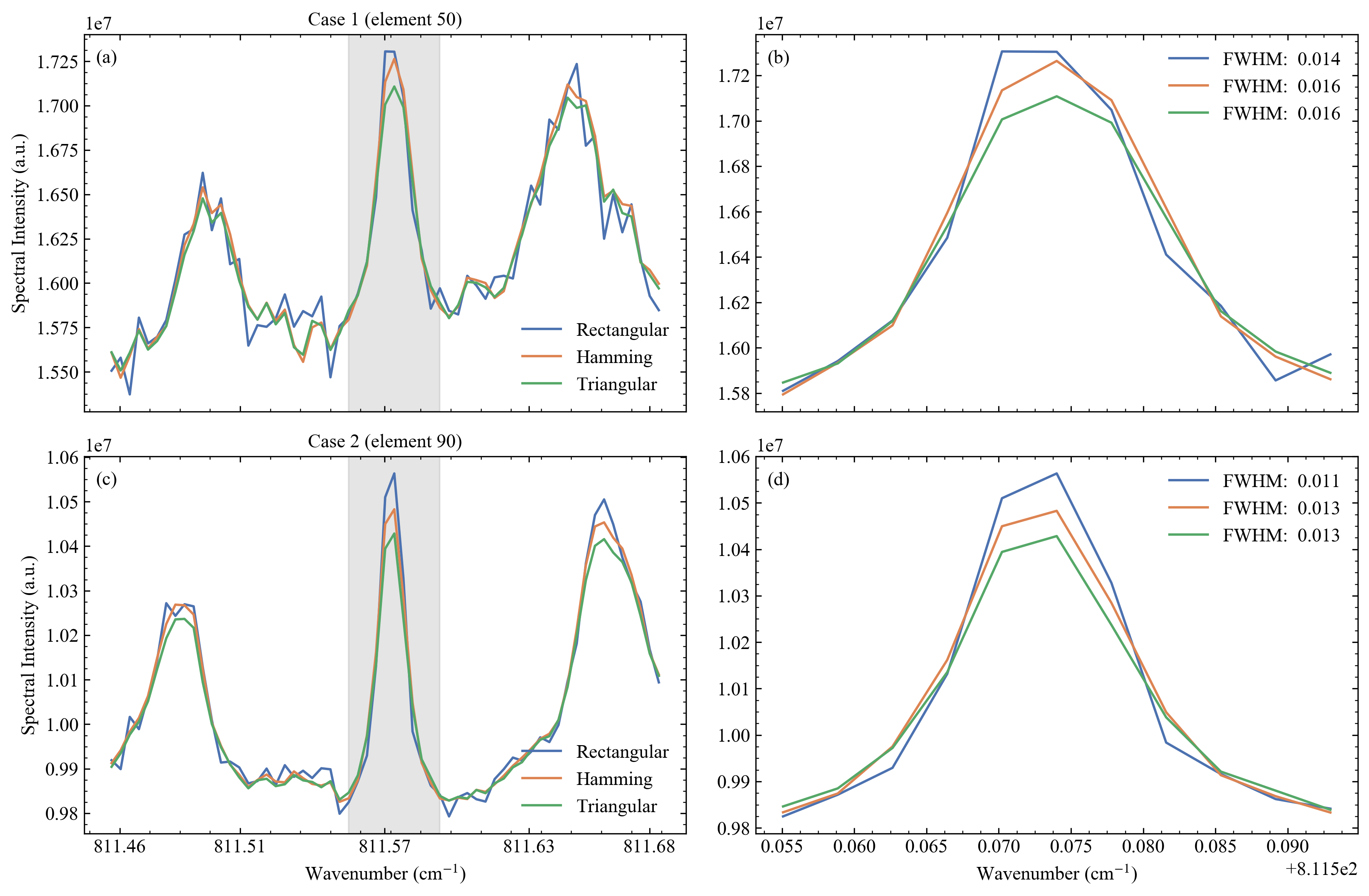}
    \caption{Comparison of apodization effects on the reconstructed spectra for two representative detector elements. Panels (a) and (c) show the spectra of Case 1 (element 50) and Case 2 (element 90), respectively, over the range 811.46--811.68 cm$^{-1}$. Panels (b) and (d) present enlarged views of the central peak regions (indicated by the gray areas in panels (a) and (c)). The blue, orange, and green curves correspond to the spectra obtained using rectangular, Hamming, and triangular apodizations, respectively. The FWHM values of the central peak are 0.014, 0.016, and 0.016 cm$^{-1}$ in panel (b), and 0.011, 0.013, and 0.013 cm$^{-1}$ in panel (d).}
    \label{fig: fig3}
\end{figure*}

Figure~\ref{fig: fig3} compares the resulting spectra for two representative detector elements (50 and 90). The spectral range is restricted to 811.46--811.68 cm$^{-1}$ (12.320--12.324 $\mu$m), covering the Mg I 12.32 $\mu$m line. The rectangular apodization preserves a narrower peak but introduces pronounced side-lobe structures in the spectral domain, whereas the Hamming and triangular apodizations suppress these structures at the cost of moderate broadening. The full width at half maximum (FWHM) of the central peak is indicated in panels (b) and (d) for each apodization method. For detector element 50 (panel (b)), the FWHM values are 0.014, 0.016, and 0.016 cm$^{-1}$ for the rectangular, Hamming, and triangular apodizations, respectively. For detector element 90 (panel (d)), the corresponding values are 0.011, 0.013, and 0.013 cm$^{-1}$. The measured broadening ratios are broadly consistent with the expected behavior of apodization functions, although deviations are present due to the intrinsic line width and observational conditions. Considering the trade-off between suppression of side structures and preservation of spectral resolution, the triangular apodization is adopted in the following analysis.

After apodization, the interferograms are transformed into the spectral domain using the Fourier transform
\begin{equation}
B(\sigma)=\int_{-\infty}^{+\infty} I(x) e^{-i 2 \pi \sigma x} dx,
\label{eq:BI}
\end{equation}
where $I(x)$ denotes the interferogram as a function of optical path difference $x$, and $B(\sigma)$ is the spectral intensity as a function of wavenumber $\sigma$.

This procedure is applied to all detector elements to obtain spectra across the full detector array. Owing to the large data volume of imaging FTIR observations, the Fourier transformation is implemented on an Nvidia Tesla V100 GPU with 16 GB of memory. Here, the GPU is not introduced simply as a parallel computing device, but is used to exploit its high-throughput fast Fourier transform (FFT) capability for repeated interferogram-to-spectrum transformations. In our implementation, this GPU-based FFT processing improves the computational efficiency by approximately one order of magnitude compared with the conventional CPU-based implementation, enabling routine processing of continuous observational datasets.

\begin{figure*}[!htbp]
        \centering
        \includegraphics[scale=0.8]{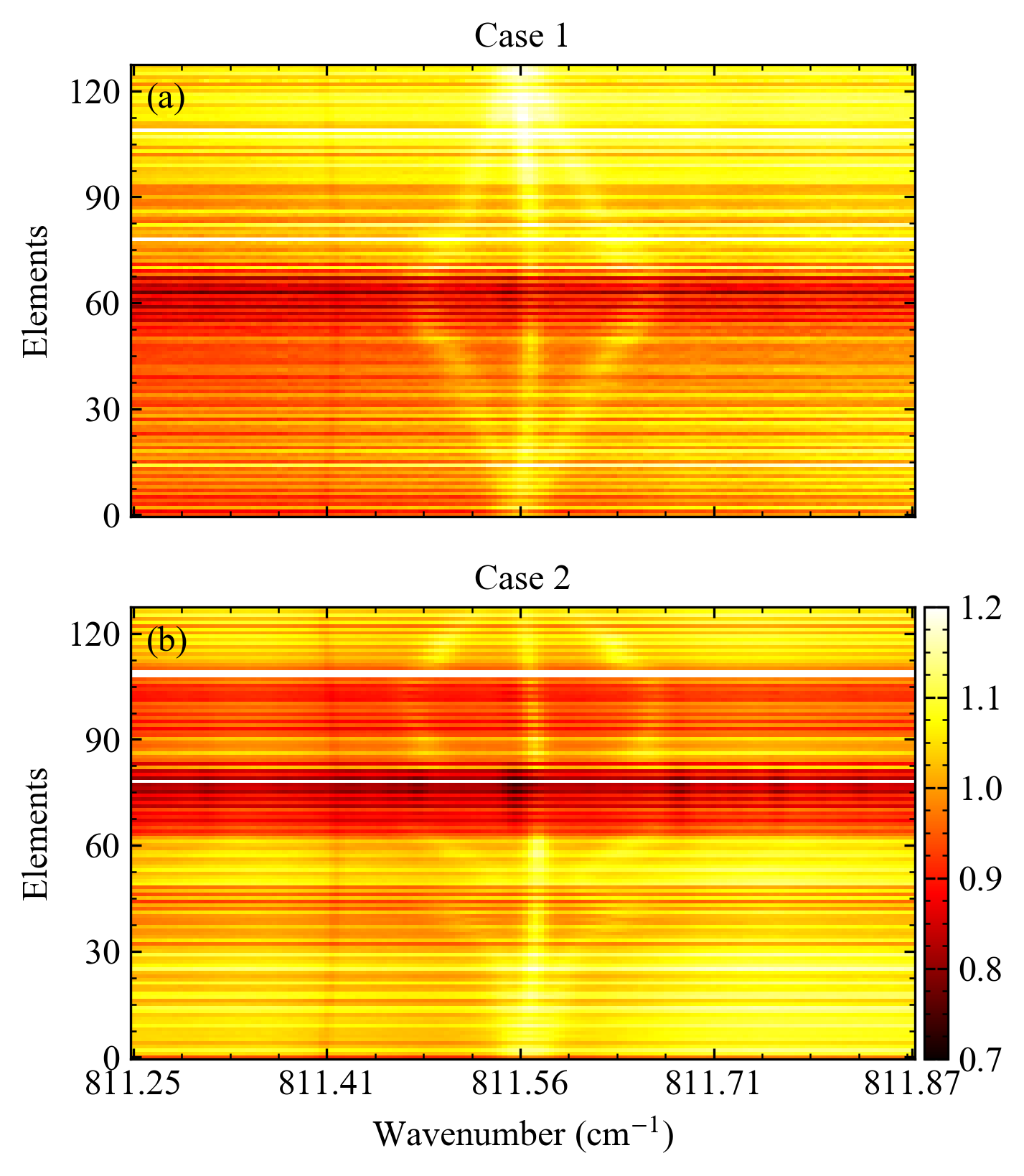}
    \caption{Reconstructed spectra for all 128 detector elements obtained using a triangular apodization. Panels (a) and (b) correspond to Case 1 and Case 2, respectively. The horizontal axis represents wavenumber (cm$^{-1}$), and the vertical axis indicates the detector element index.}
    \label{fig: fig4}
\end{figure*}

To facilitate subsequent analysis, a narrower spectral window around the Mg I 12.32 $\mu$m line is selected. Specifically, the range 811.25--811.87 cm$^{-1}$ (12.317--12.327 $\mu$m) is used, which retains the relevant spectral structure for further calibration. Figure~\ref{fig: fig4} shows the reconstructed spectra for all 128 detector elements in two representative cases. The horizontal axis corresponds to wavenumber, and the vertical axis represents the detector element index. These spectra provide the basis for subsequent calibration of detector- and spectral-dependent non-uniformities.

\subsection{Non-uniformity Correction}
\label{sect:correction}

The spectral distributions obtained in Section~\ref{sect:transformation} exhibit systematic non-uniformities arising from both detector response and wavelength-dependent instrumental transmission. These effects are coupled in the imaging FTIR data and are therefore treated jointly through a flat-field measurement approach. Unlike point-source observations, the imaging configuration provides flat-field measurements across all detector elements, enabling direct construction of a correction matrix that accounts for both detector-element-dependent and spectral-dependent responses.

\subsubsection{Flat-field Measurement}
\label{sect:flatfield}

The flat-field observations were obtained by randomly pointing the telescope to a quiet-Sun region, similar to the method of \citet{Cai2017}. To characterize the combined non-uniform response of the imaging FTIR system, eight flat-field interferograms are used for each correction matrix. The raw flat-field data are recorded in the same form as the science observations, namely as interferograms for all 128 detector elements. Therefore, each flat-field interferogram is processed using the same interferogram-to-spectrum procedure described in Section~\ref{sect:transformation}, including apodization, Fourier transformation, and spectral extraction around the Mg I 12.32 $\mu$m line. The median of the eight flat-field spectral distributions is then computed to obtain a representative flat-field distribution, which contains both detector-element-dependent non-uniformities and spectral-dependent modulation, as well as intrinsic solar spectral features present in the quiet-Sun spectra.

\begin{figure*}[!htbp]
        \centering
        \includegraphics[scale=0.8]{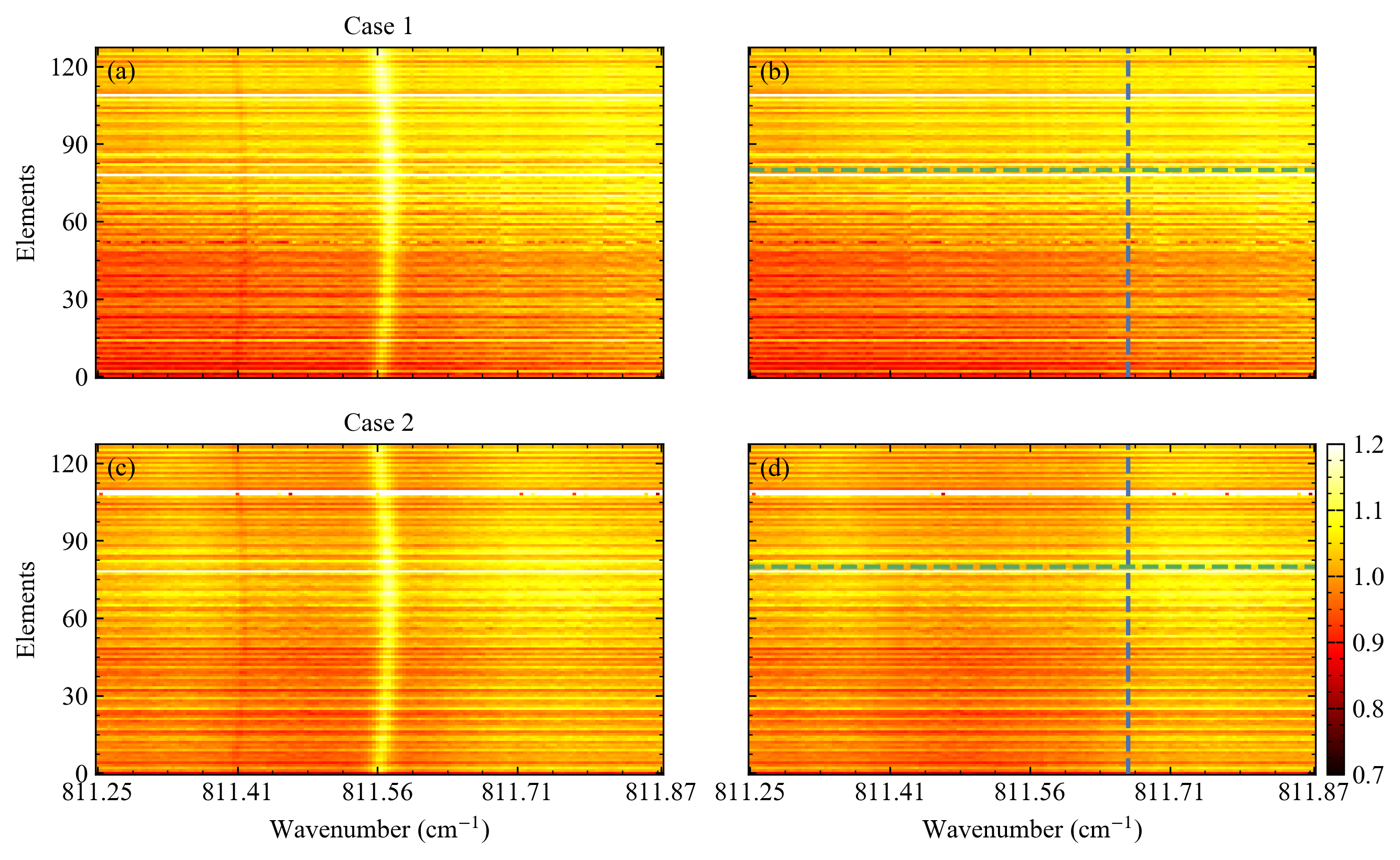}
    \caption{Construction of the flat-field correction for two representative cases. Panels (a) and (c) show the median flat-field distributions for Case 1 and Case 2, respectively, over the range 811.25--811.87 cm$^{-1}$ (12.317--12.327 $\mu$m), including all 128 detector elements. Panels (b) and (d) present the corresponding flat-field correction matrices after removal of the spectral line contribution, incorporating both detector-element and spectral-dependent responses. In panels (b) and (d), vertical blue dashed lines indicate representative detector-element-dependent non-uniformity (10.04\% for Case 1 and 11.36\% for Case 2), while horizontal green dashed lines indicate spectral-dependent non-uniformity (3.29\% and 3.65\%, respectively). The horizontal axis represents wavenumber (cm$^{-1}$), and the vertical axis indicates the detector element index.}
    \label{fig: fig5}
\end{figure*}

To construct a proper flat-field, solar spectral-line contributions must be removed from the median flat-field distribution. The quiet-Sun Mg I feature is clearly resolved in the median flat-field distributions shown in Figures~\ref{fig: fig5}(a) and (c). Its median fitted peak enhancement relative to the local continuum is 9.8\% in Case 1 and 10.1\% in Case 2, and its median FWHM is approximately 0.0184~cm$^{-1}$ (about 4.4 spectral pixels) in both cases. It is therefore removed explicitly rather than treated as a weak or unresolved feature. For each detector element, the feature is modeled over a 25-pixel interval as a Gaussian superposed on a locally linear continuum, and only the fitted Gaussian component is subtracted, leaving the local continuum unchanged. This operation is applied exclusively to the flat spectra when constructing the instrumental correction matrix and is not applied to the Mg I profiles in the science spectra. For the representative spectra at detector element 50 in Case 1 and detector element 90 in Case 2, repeating the complete reduction with 21- and 29-pixel fitting intervals changes the inferred Doppler velocity of the central component by no more than 0.019~km~s$^{-1}$ and its fitted FWHM by no more than 0.00026~cm$^{-1}$. The corresponding continuum-normalized central-component peak intensity changes by no more than 0.033\% in Case 1 and 0.058\% in Case 2. These results demonstrate that the removal is insensitive to reasonable changes in the fitting interval. A weak absorption feature located on the short-wavenumber side of the selected spectral window is also removed. Since this feature spans only about four spectral pixels, its affected pixels are replaced by local linear interpolation from neighboring continuum points. The resulting processed flat-field distribution mainly reflects the instrumental response rather than solar spectral-line structures. A two-dimensional correction matrix is then constructed from this processed flat-field distribution and normalized by its median value to preserve the overall intensity scale. Dividing the observed spectra by this correction matrix simultaneously corrects the detector-element-dependent and spectral-dependent non-uniformities.

For the primary reductions, we adopt the flat-field set acquired closest in time to each science observation; the corresponding flat--science intervals are approximately 1.5 hr for Case 1 and 8 minute for Case 2. To evaluate the temporal robustness of the calibration, all 40 Case-1 science exposures and all 200 Case-2 science exposures were reprocessed using earlier flat-field observations while keeping all other processing steps and parameters unchanged. For Case 1, the alternative flat field was acquired approximately 23 hr 43 minutes before the science observation, whereas for Case 2 it was acquired approximately 45 hr 18 minutes earlier.

The Mg I triplet retains a similar overall morphology in both comparisons. To avoid mixing the effect of flat-field selection with the optional residual-pattern correction, the quantitative diagnostics are measured at this pre-correction stage from detector element 50 in Case 1 and detector element 90 in Case 2. When the earlier flat fields are used, the fitted peak enhancement of the central Mg I component relative to the local continuum changes from 5.74\% to 5.57\% in Case 1 and from 8.85\% to 8.84\% in Case 2. Relative to the closest-flat results, the inferred Doppler velocity of the central component changes by 0.131~km~s$^{-1}$ in Case 1 and 0.023~km~s$^{-1}$ in Case 2. The fitted central FWHM changes from 0.0156 to 0.0182~cm$^{-1}$ in Case 1 and from 0.0148 to 0.0154~cm$^{-1}$ in Case 2. These results show that the overall spectral morphology, relative peak enhancement, and central-component position are robust for the tested intervals. The measurable FWHM change in Case 1 nevertheless indicates that flat fields acquired at different times are not strictly interchangeable for precision line width measurements. We therefore retain the closest flat field for the primary reduction. In routine AIMS observations, two flat-field sequences are acquired each observing day, one before and one after the science observations. The temporally closest set is selected for calibration, ensuring that the flat--science interval does not exceed 6 hr.

Figure~\ref{fig: fig5} illustrates the flat-field measurement process. Panels (a) and (c) show the median flat-field distributions for Case 1 and Case 2, respectively, over the range 811.25--811.87 cm$^{-1}$. Panels (b) and (d) present the resulting flat-field correction matrices after removal of the spectral line contribution.
The magnitude of the non-uniformities can be quantified from the flat-field distributions. For Case 1 (panel (b)), the detector-element-dependent non-uniformity is approximately 10.04\%, while the spectral-dependent non-uniformity is about 3.29\%. For Case 2 (panel (d)), the corresponding values are 11.36\% and 3.65\%.

\subsubsection{Spectral Curvature Correction}

After flat-field correction, residual systematic shifts in spectral line position remain across detector elements. This effect appears as a curvature of the spectral line as a function of detector index and is primarily caused by detector-element-dependent differences in the OPD sampling.

To quantify this effect, cubic spline interpolation is applied to the median flat-field spectra shown in Figures~\ref{fig: fig5}(a) and (c) before removal of the Mg I feature, and the centroid of the Mg I 12.32 $\mu$m line is determined for each detector element. The centroid positions are then used to derive spectral curvature parameters describing the relative shift of the spectral axis as a function of detector index. These parameters are subsequently applied to realign the spectra. The magnitude of the spectral curvature is characterized by the maximum centroid shift across the detector array. The maximum shift is approximately 0.01 cm$^{-1}$ in both Case 1 and Case 2, indicating a comparable level of residual spectral curvature in the two observations.

\begin{figure*}[!htbp]
        \centering
        \includegraphics[scale=0.8]{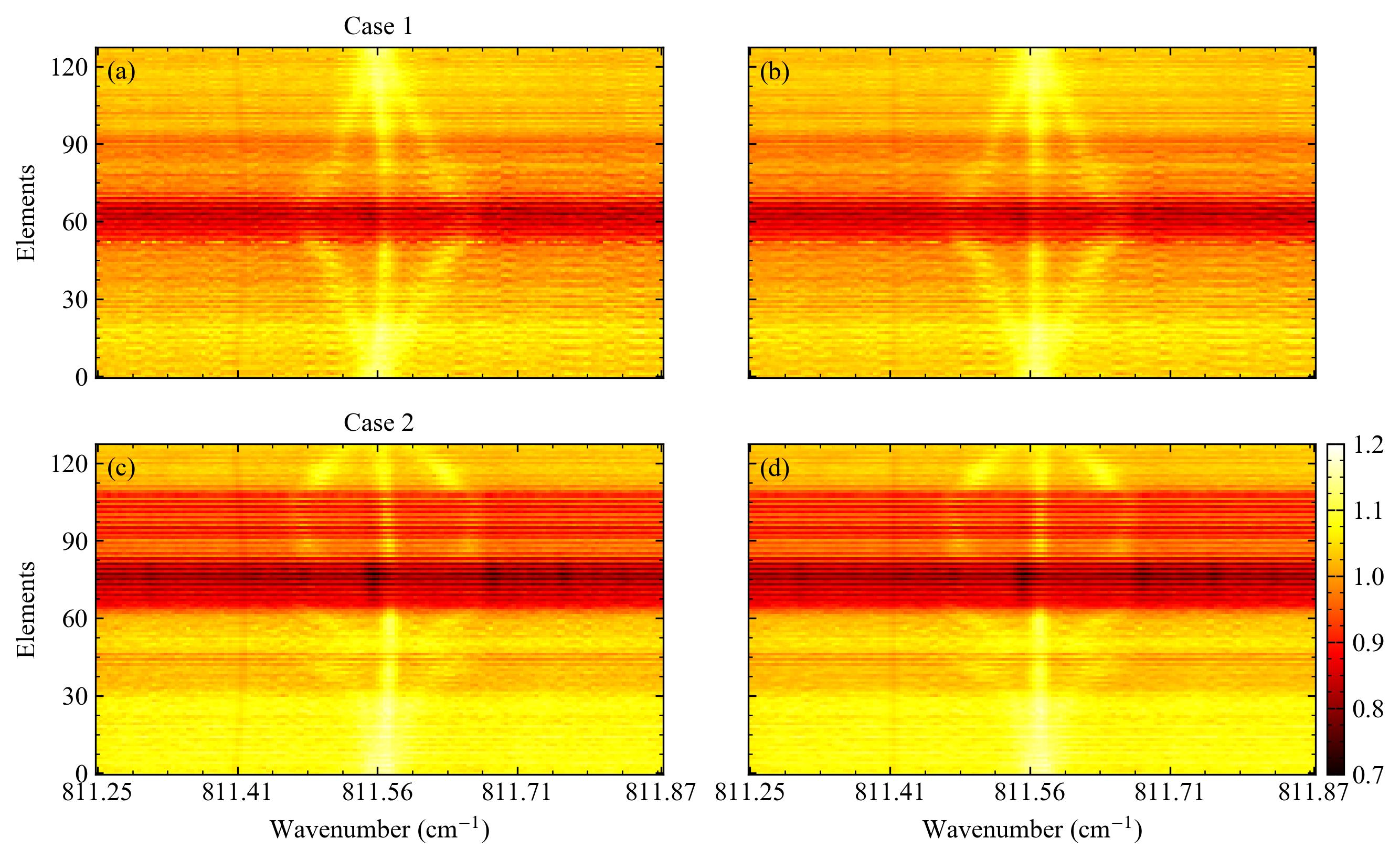}
    \caption{Calibration results for the spectral distributions. Panels (a) and (c) show the spectra after flat-field correction. Panels (b) and (d) show the results after applying spectral curvature correction. After correction, the spectral features are consistently aligned across all detector elements. The horizontal axis represents wavenumber (cm$^{-1}$), and the vertical axis indicates the detector element index.}
    \label{fig: fig6}
\end{figure*}

Figure~\ref{fig: fig6} shows the calibration results. Panels (a) and (c) present the spectra after flat-field correction. Panels (b) and (d) show the results after applying spectral curvature correction. After correction, the spectral features are well aligned across all detector elements.

\subsection{Correction of Residual Structured Patterns}
\label{sect:noise}

After the calibration steps described in Section~\ref{sect:correction}, the major detector-element-dependent and spectral-dependent non-uniformities are largely removed. 
However, weak residual structured patterns may still persist in the reconstructed spectral distributions. These residuals cannot be fully characterized by the flat-field-based calibration alone and may be related to detector nonlinearity, background-dependent response variations, and small residual errors in the instrumental correction. The correction of these residual structures is treated as an optional processing step, depending on the requirements of the scientific analysis. 

\subsubsection{Median-based Row Normalization}
\label{sect:median_row}

After spectral curvature correction, residual stripe-like structures can still appear as small detector-element-dependent intensity fluctuations. A direct filtering of the full two-dimensional spectral distribution could affect the physical intensity structure, especially in observations containing sunspots. Therefore, we do not directly divide the spectra by a smoothed two-dimensional image. Instead, a median-based row-normalization procedure is used to suppress small-scale row-to-row fluctuations while preserving the large-scale spatial intensity distribution.

For each detector element, a representative intensity level is first estimated by taking the median value along the spectral dimension. Because the Mg I 12.32 $\mu$m emission feature occupies only a limited fraction of the selected spectral window, this median value mainly represents the local continuum level and is only weakly affected by the line core. The two-dimensional spectral distribution is then divided by this detector-element-dependent median-intensity sequence to remove multiplicative row-to-row variations. The median-intensity sequence is subsequently smoothed along the detector-element direction with a one-dimensional median filter using a three-point window, and the smoothed sequence is multiplied back into the normalized spectra. The three-point window provides localized smoothing that is sufficient to suppress isolated detector-element fluctuations while minimizing the smoothing of genuine spatial variations.

\begin{figure*}[!htbp]
        \centering
        \includegraphics[scale=0.8]{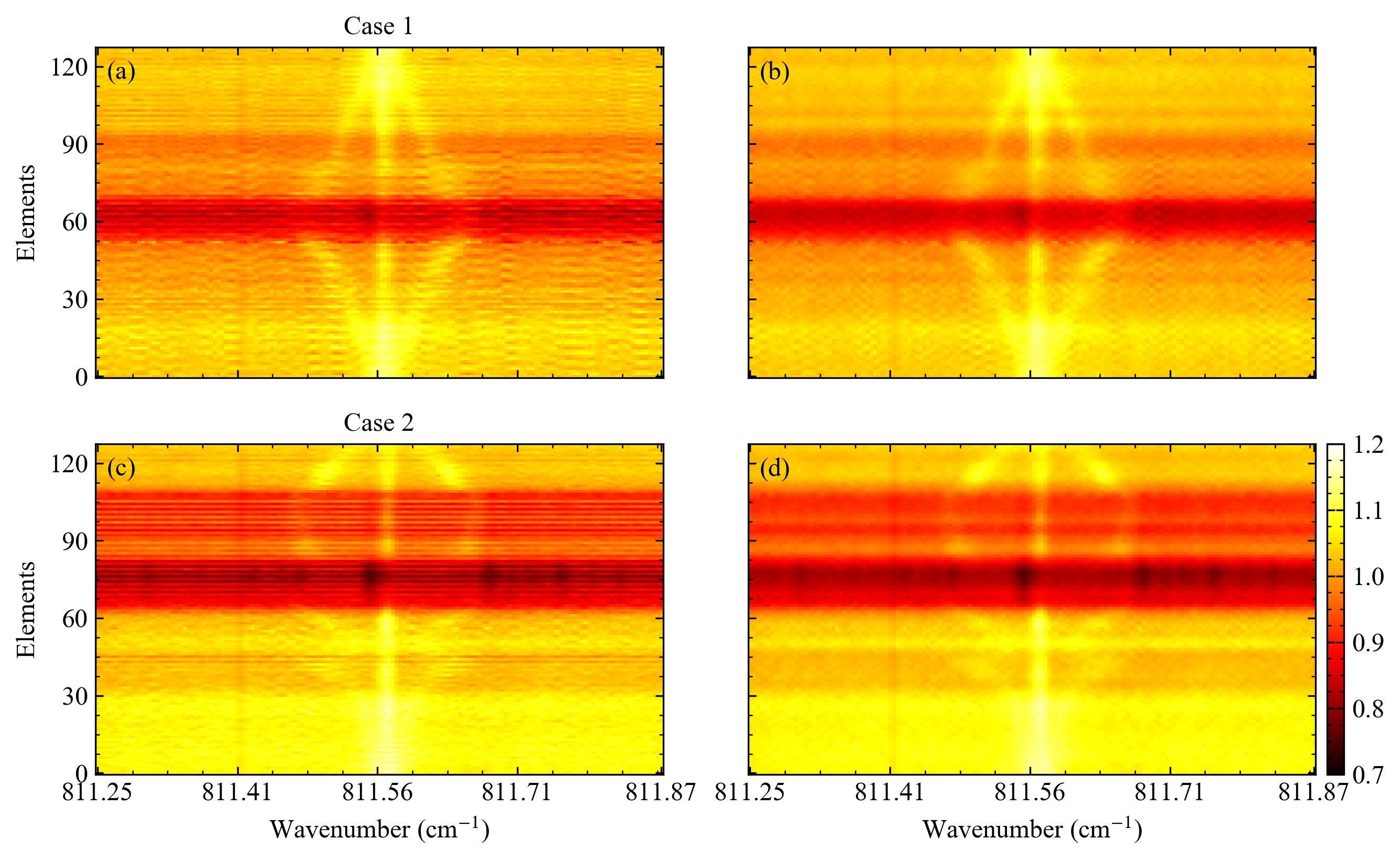}
    \caption{Correction of residual structured patterns for two representative cases. Panels (a) and (c) show the spectral distributions after median-based row normalization, which suppresses small-scale detector-element-to-detector-element intensity fluctuations while preserving the large-scale spatial intensity distribution. Panels (b) and (d) show the results after the subsequent wavelet-based suppression of residual structured patterns. The horizontal axis represents wavenumber (cm$^{-1}$), and the vertical axis indicates the detector element index.}
    \label{fig: fig7}
\end{figure*}

This procedure replaces high-frequency detector-element-to-detector-element fluctuations with a smoothed spatial envelope. Thus, the large-scale spatial intensity distribution, including the sunspot contour, is retained rather than removed. Panels (a) and (c) of Figure~\ref{fig: fig7} show the spectral distributions after this median-based row normalization for the two representative cases.

\subsubsection{Wavelet-based Suppression of Residual Patterns}
\label{sect:wavelet}

After the median-based row normalization, weaker residual structured patterns may still remain. To further reduce these residuals, a wavelet-based filtering step is optionally applied to the normalized spectral distribution. Wavelet transform provides a multi-scale decomposition of the data, allowing residual structured components to be attenuated according to their spatial-frequency characteristics \citep{Donoho1995}.

In this work, a two-dimensional discrete wavelet transform with a Daubechies db4 basis is applied with two decomposition levels. Before the wavelet decomposition, the spectral distribution is shifted by subtracting unity, so that the filtering is applied to the residual component around the normalized background level. For each decomposition level, soft-thresholding is applied selectively to the horizontal-detail coefficients, while the vertical and diagonal detail coefficients are retained. The threshold is defined as
\begin{equation}
T = \sigma \sqrt{2 \ln N},
\end{equation}
where $\sigma$ is a smoothing parameter and $N$ is the total number of pixels in the two-dimensional spectral distribution. In the present application, $\sigma=0.05$ is adopted. After inverse wavelet transformation, unity is added back to recover the corrected spectral distribution.

This wavelet-based step can further suppress weak residual stripe-like structures while retaining the characteristic Zeeman-triplet structure. Panels (b) and (d) of Figure~\ref{fig: fig7} show the results after the subsequent wavelet-based correction. Compared with panels (a) and (c), the residual structured patterns are reduced, and the spectral maps become more uniform and visually clearer, while the overall Zeeman-triplet morphology remains preserved.

The processing framework described above combines interferogram-to-spectrum transformation, flat-field-based calibration, spectral curvature correction, and optional residual-pattern correction into a unified procedure. The optional correction is designed to improve the uniformity and clarity of the spectral maps by suppressing residual instrumental patterns. We assessed its influence by holding the db4 decomposition level fixed at 2 and varying $\sigma$ from 0.03 to 0.07 around the adopted value of 0.05. Relative to the $\sigma=0.05$ result, the fitted peak enhancement of the central Mg I component relative to the local continuum changes by no more than 0.09 percentage points. The inferred central-component Doppler velocity changes by no more than 0.15~km~s$^{-1}$, and the central-component FWHM changes by no more than 0.00044~cm$^{-1}$. The fitted Zeeman splitting, defined here as the separation between the two outer Zeeman components, changes by no more than 0.00028~cm$^{-1}$. This corresponds to a change of approximately $3$~G in the inferred magnetic-field strength, or 0.19\% of the value obtained with $\sigma=0.05$. These small variations indicate that the continuum-relative peak enhancement, Doppler velocity, line width, and inferred magnetic-field strength remain stable over the tested range of $\sigma$.

The comparison in Figure~\ref{fig: fig7} and this sensitivity test show that the optional correction reduces weak residual patterns, while the tested values of $\sigma$ produce only small changes in the relevant spectral and magnetic diagnostics for the two cases examined here. We therefore apply this step when residual stripe-like patterns remain and improved uniformity and clarity of the spectral maps are required. It may be omitted when the preceding calibration steps already provide sufficiently clean spectral maps.

\section{Results and Discussion}
\label{sect:result and discussion}

The proposed data processing method is applied to AIMS imaging FTIR observations \citep{2025RAA....25g5020D} to evaluate its performance under practical observing conditions.

\subsection{Results}

\subsubsection{Spectral Reconstruction}

We first examine the spectra reconstructed after applying the calibration procedures described in Section~\ref{sect:methods}, together with the optional residual-pattern correction introduced in Section~\ref{sect:noise}. For physical interpretation, the spectral coordinate is converted from wavenumber (cm$^{-1}$) to wavelength ($\mu$m).

\begin{figure*}[!htbp]
        \centering
        \includegraphics[scale=0.8]{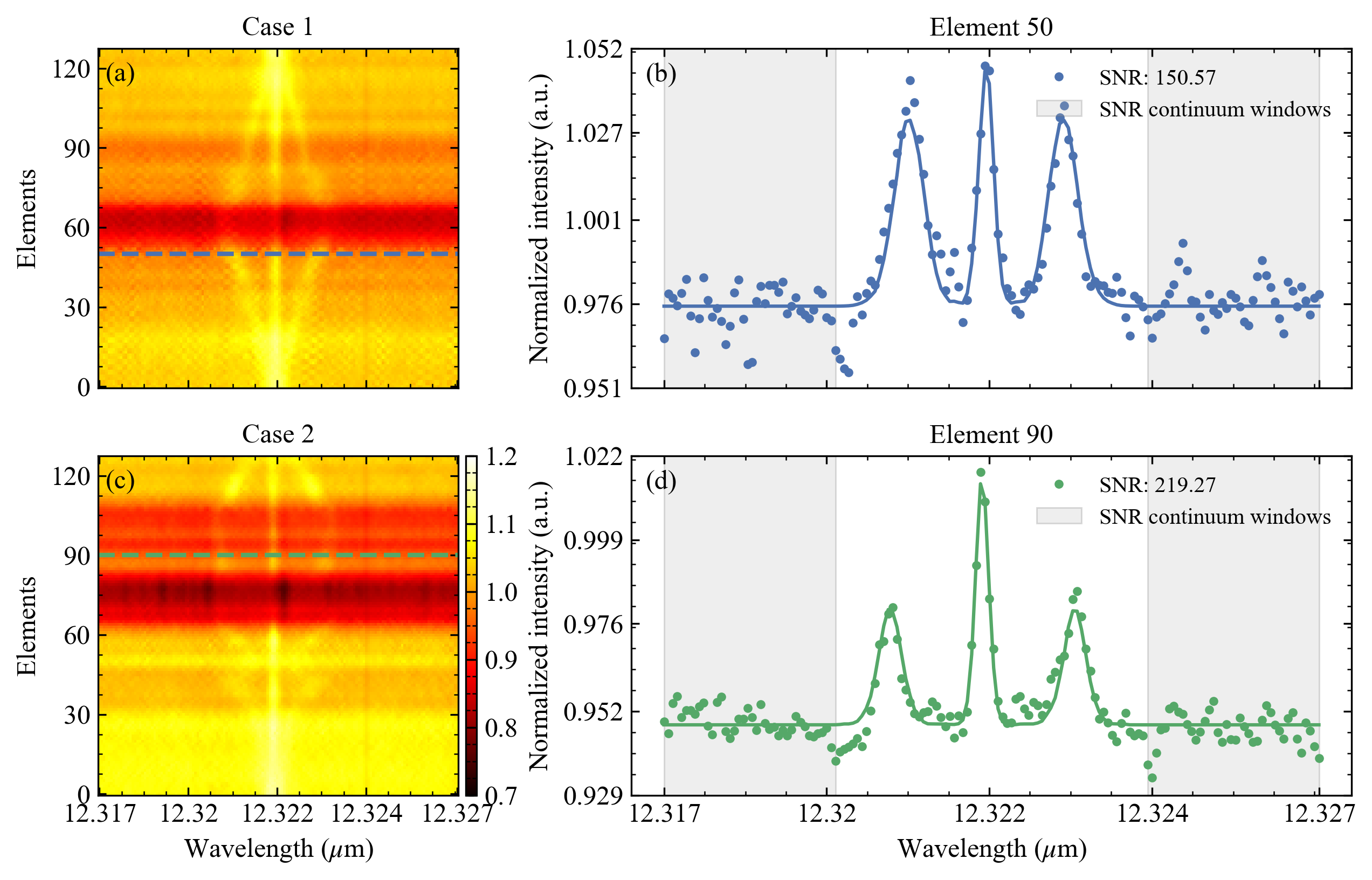}
    \caption{Reconstructed spectra after applying the calibration and optional residual-pattern correction described in Sections~\ref{sect:correction} and \ref{sect:noise}. Panels (a) and (c) show the spectral distributions reconstructed from all 128 detector elements for Case 1 and Case 2, respectively. Panels (b) and (d) present representative one-dimensional spectra extracted from detector element 50 in Case 1 and detector element 90 in Case 2, respectively. The horizontal axis represents wavelength ($\mu$m). The vertical axis indicates the detector element index in panels (a) and (c), and normalized intensity in arbitrary units in panels (b) and (d). The signal-to-noise ratio (SNR) values are 150.57 in panel (b) and 219.27 in panel (d). The shaded regions in panels (b) and (d) indicate the two line-free continuum windows, 12.317198--12.319665 and 12.324156--12.326624~$\mu$m, used to calculate the SNR. The characteristic Zeeman triplet structure of the Mg I 12.32 $\mu$m line remains clearly identifiable after processing.}
    \label{fig: fig8}
\end{figure*}

Figure~\ref{fig: fig8} shows the reconstructed spectral distributions and representative one-dimensional spectra for the two cases. For each case, the reconstructed distribution is obtained by taking the median intensity over all science exposures at each wavelength. Panels (a) and (c) present the resulting spectra from all 128 detector elements, while panels (b) and (d) show representative profiles extracted from detector element 50 in Case 1 and detector element 90 in Case 2, respectively.

The reconstructed spectra clearly preserve the characteristic Zeeman triplet structure of the Mg I 12.32 $\mu$m line. This structure is consistently visible across the detector array, indicating that the calibration and optional residual-pattern correction effectively reduce detector-element-dependent and spectral-dependent non-uniformities without removing the overall triplet structure. 

For reproducibility, the signal-to-noise ratio (SNR) is defined as
\begin{equation}
{\rm SNR}=\widetilde{I}_{\rm c}/\sigma_{\rm c},
\end{equation}
where $\widetilde{I}_{\rm c}$ is the median normalized intensity of the continuum samples and $\sigma_{\rm c}$ is the standard deviation of the same samples, i.e., their rms fluctuation about the mean. The continuum samples are taken from the two line-free wavelength windows 12.317198--12.319665 and 12.324156--12.326624~$\mu$m, excluding the Mg I triplet. These windows are indicated by the shaded regions in panels (b) and (d) of Figure~\ref{fig: fig8}. The resulting SNRs are 150.57 for Case 1 and 219.27 for Case 2.

\subsubsection{Application to Raster Scan Observations}

In addition to the reconstruction of spectra from individual detector elements, imaging FTIR observations require consistent reconstruction across both spectral and spatial dimensions when raster scan datasets are processed. To evaluate this capability, the proposed method is applied to AIMS imaging FTIR raster scan observations.

\begin{figure*}[!htbp]
        \centering
        \includegraphics[scale=0.43]{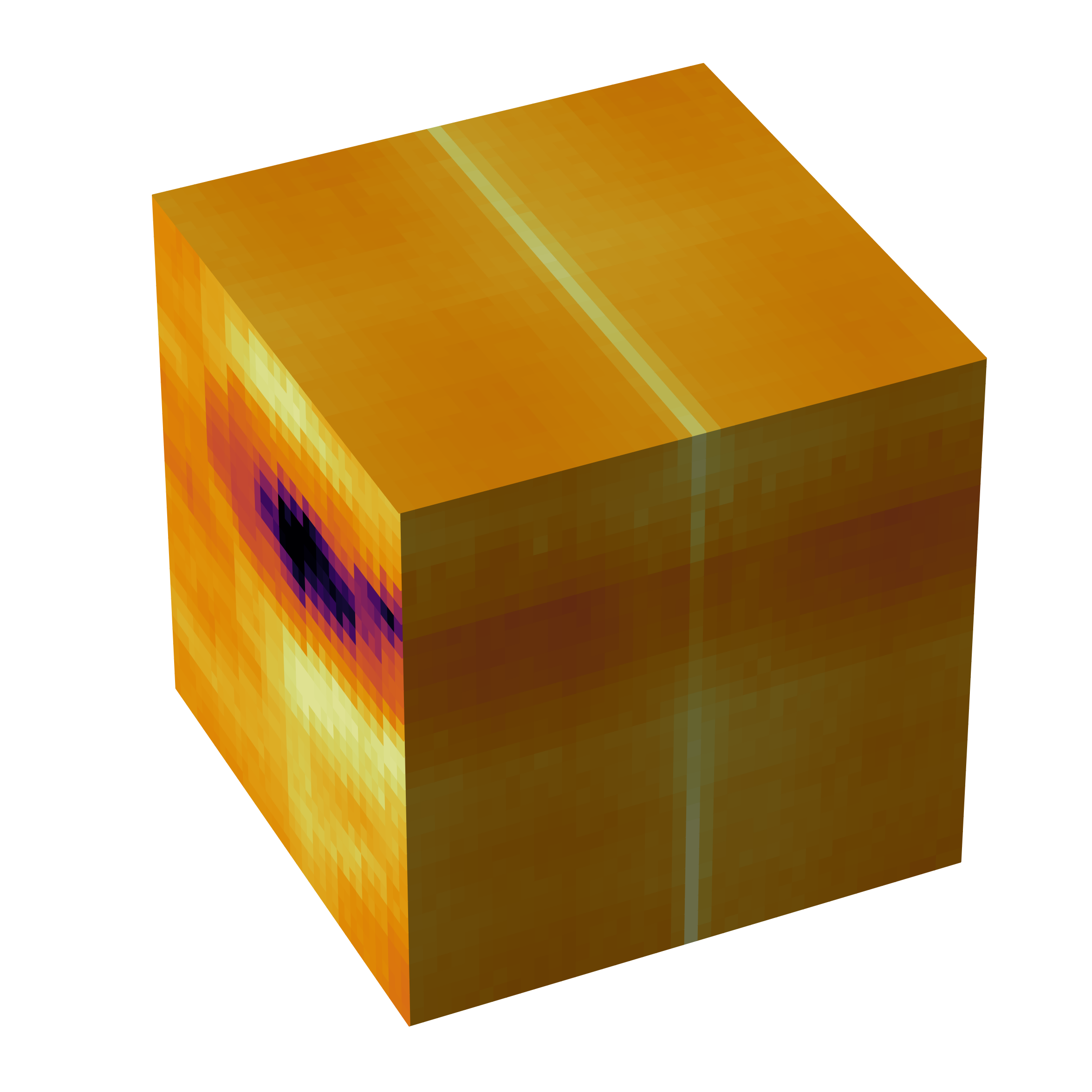}
    \caption{Visualization of the reconstructed data cube from AIMS imaging FTIR raster scan observations of NOAA AR14317 on 2025 December 27. The data cube is organized along wavelength, detector element, and scan step. The median intensity planes along different pairs of dimensions, namely detector--scan, wavelength--detector, and wavelength--scan, are shown to provide a compact representation of the three-dimensional dataset. The umbra and penumbra structures are clearly resolved in the detector--scan plane, while coherent spectral behavior is maintained along the wavelength dimension. This demonstrates that the method enables consistent reconstruction of both spectral and spatial information from raster scan observations.}
    \label{fig: fig9}
\end{figure*}

Figure~\ref{fig: fig9} visualizes the reconstructed data cube obtained from observations of NOAA AR14317 on 2025 December 27. The data cube is organized along three dimensions: wavelength, detector element, and scan step. Median projections along different pairs of dimensions are used to provide a compact representation of the reconstructed three-dimensional dataset.

The detector--scan plane shows clear spatial structures, including the sunspot umbra and penumbra. Meanwhile, the wavelength-related projections retain coherent spectral behavior across the scan. These results show that the proposed method can preserve both the spectral structure and the spatial coherence of imaging FTIR observations. Therefore, the same processing framework can be applied to sit-and-stare observations for detector-resolved spectral reconstruction and to raster scan observations for spectral--spatial data cube construction.

\subsection{Discussion}

\subsubsection{Method Performance and Applications}

The results demonstrate that the proposed method provides a consistent framework for reconstructing and calibrating AIMS imaging FTIR spectra. The reconstructed spectral distributions show good consistency across all 128 detector elements, while the characteristic Zeeman triplet structure of the Mg I 12.32 $\mu$m line remains clearly identifiable. 

For the datasets examined here, these results indicate that the principal calibration procedures effectively reduce detector-element-dependent and spectral-dependent non-uniformities while preserving the principal morphology of the Mg I line.

A key feature of the method is that it uses the imaging capability of the AIMS instrument in the calibration process. Instead of treating spectra from different detector elements as independent one-dimensional measurements, the framework constructs correction procedures along both the spectral and detector-element dimensions. This is important for imaging FTIR observations, where detector response, spectral-dependent modulation, and spectral curvature are coupled in the reconstructed spectral distributions.

The application to raster scan observations further shows that the method can preserve spatial consistency. The reconstructed spectral--spatial data cube maintains coherent spectral behavior along the wavelength dimension while resolving solar structures in the detector--scan plane. Therefore, the same processing framework is applicable to both sit-and-stare observations for temporal analysis at a fixed solar position and raster scan observations for spatially resolved spectral mapping.

\subsubsection{Limitations and Scope}
\label{sect:limitations}

The present method is developed for the narrow spectral interval around the Mg I 12.32 $\mu$m line used for magnetic-field measurements. Within this range, it corrects detector-element-dependent and spectral-dependent response variations, spectral curvature, and row-to-row intensity variations, with an optional wavelet step for suppressing residual stripe-like patterns.

The calibrated result depends on the quality and temporal representativeness of the flat-field data. Imperfections in the flat spectra, or changes in detector response between the flat-field and science observations, may leave residual non-uniformities and introduce systematic differences in the fitted line parameters. We therefore inspect the flat frames and use the flat field closest in time to each science observation.

In regions with strong velocity or magnetic-field gradients, the flat-field and spectral-curvature corrections do not impose a fixed line position or profile, and the median-based row normalization applies only a wavelength-independent scaling. The wavelet correction remains optional; the tested values of $\sigma$ produce only small changes in the Doppler velocity, FWHM, and inferred magnetic-field strength, but the relevant diagnostics should be verified when it is applied to strongly structured regions.

The main scope limitation is that the method has not been validated for the broader AIMS spectral modes with bandwidths of approximately 0.1 and 3~$\mu$m. These wider spectral ranges will require additional broad-band calibration and validation, which are beyond the scope of this work and will be addressed in future studies.

\section{Conclusions}
\label{sect:conclusion}

In this work, we have developed a dedicated data-processing method for mid-infrared observations obtained with the AIMS imaging FTIR. The processing framework combines interferogram apodization, Fourier transformation, spectral extraction, flat-field-based correction of detector-element-dependent and spectral-dependent non-uniformities, spectral curvature correction, and optional suppression of residual structured patterns. These procedures are designed to reconstruct the intrinsic spectral distribution of the Mg I 12.32 $\mu$m line while improving the consistency of the spectra reconstructed from all detector elements. To improve computational efficiency, the Fourier transformation step, which represents the main computational bottleneck for large interferogram datasets, is implemented on a GPU. Compared with the conventional CPU-based implementation used in our tests, this implementation improves the processing efficiency by approximately one order of magnitude.

The comparison of different apodization functions shows that triangular apodization provides a balanced trade-off between suppressing side-lobe structures and preserving spectral resolution. In the processed spectra, the identified Mg I 12.32 $\mu$m line has a representative FWHM of about 0.013 cm$^{-1}$ for the case with an optical path difference of 132 cm. This value is broader than the FWHM of about 0.0086 cm$^{-1}$ reported for a Fourier transform spectrometer with an optical path difference of 180 cm \citep{2023RAA....23l5010B}, but slightly narrower than the FWHM of about 0.017 cm$^{-1}$ obtained with an optical path difference of 100 cm by \citet{1983ApJ...269L..61B}. 

Application of AIMS imaging FTIR observations demonstrates that the reconstructed spectra preserve the characteristic Zeeman triplet structure of the Mg I 12.32 $\mu$m line and show good consistency across detector elements. The representative spectra achieve SNRs of 150.57 and 219.27 in the two analyzed cases, respectively. When applied to raster scan observations, the method enables coherent reconstruction of spectral--spatial data cubes, in which solar structures such as sunspot umbrae and penumbrae are clearly resolved. These results demonstrate that the same processing framework can be applied to both sit-and-stare and raster scan modes.

Overall, within the observing conditions and the narrow spectral interval around the Mg I 12.32 $\mu$m line examined here, the proposed method provides a reproducible framework for AIMS imaging FTIR data reduction. It converts raw detector-element interferograms into calibrated spectra while retaining the principal morphology of the Mg I Zeeman triplet and improving spectral consistency across the detector array. The flat field closest in time to the science observation is adopted, and the optional wavelet correction is applied when residual stripe-like patterns need to be suppressed. The resulting spectra provide a basis for quantitative magnetic-field diagnostics using the Mg I 12.32 $\mu$m line. Application to the broader AIMS spectral modes will require additional broad-band calibration and validation.

\FloatBarrier

\section*{Acknowledgments}
This work was supported by the National Key R\&D Program of China (grant No. 2021YFA1600500), the National Natural Science Foundation of China (grant Nos. 11427901, 12373115, and 12003051), the Youth Innovation Promotion Association CAS (grant No. 2023061), and the Xinjiang Talent Development Fund (grant No. XJRC-2025-KJ-YJ-CXPT-179).

\bibliography{wjl26}{}
\bibliographystyle{aasjournal}

\end{document}